\documentclass[sigconf]{acmart}

\AtBeginDocument{%
  }

\copyrightyear{2027}
\acmYear{2027}
\setcopyright{cc}
\setcctype{by}
\acmConference[IUI '27]{32nd International Conference on Intelligent User Interfaces}{February 08--11, 2027}{Helsinki, Finland}
\acmBooktitle{32nd International Conference on Intelligent User Interfaces (IUI '27), February 08--11, 2027, Helsinki, Finland}
\acmDOI{10.1145/3817122.3872785}
\acmISBN{979-8-4007-2765-8/2027/02}

\usepackage[ruled]{algorithm2e}
\usepackage{booktabs}
\usepackage{multirow}
\usepackage{graphicx}
\usepackage{subcaption}

\begin{document}

\title{Leveraging Dialogues for Contribution Attribution in Human--AI Co-Writing}

\author{Minju Park}
\affiliation{
    \department{Computer Science}
  \institution{University of British Columbia}
  \city{Vancouver}
  \state{British Columbia}
  \country{Canada}
}
\email{minju.park@ubc.ca}
\author{Cristina Conati}
\authornote{The authorship order is based on relative contributions, with Conati and Yoon having contributed equally.}
\affiliation{
\department{Computer Science}
  \institution{University of British Columbia}
  \city{Vancouver}
  \state{British Columbia}
  \country{Canada}
}
\email{conati@cs.ubc.ca}
\author{Dongwook Yoon}
\authornotemark[1]
\affiliation{
\department{Computer Science}
  \institution{University of British Columbia}
  \city{Vancouver}
  \state{British Columbia}
  \country{Canada}
}
\email{yoon@cs.ubc.ca}
\author{Vered Shwartz}
\authornotemark[1]
\affiliation{
\department{Computer Science}
  \institution{University of British Columbia}
  \city{Vancouver}
  \state{British Columbia}
  \country{Canada}
}
\email{vshwartz@cs.ubc.ca}

\renewcommand{\shortauthors}{Park et al.}

\begin{abstract}
    Chat-based large language model (LLM) assistants have transformed AI-assisted writing into a multi-turn human--AI co-writing process. With this shift, understanding how much each party contributed becomes important, especially in contexts where writers need to reflect on or account for their AI use. However, attributing these contributions is difficult because ideas and wording can be introduced, revised, and combined repeatedly across human and AI turns, making their origins hard to recover from the final artifact alone. The dialogue underlying co-writing records how words and ideas emerge and evolve, making it a rich but underexplored source of evidence for attribution. We therefore present two approaches that leverage this dialogue to attribute form and content contributions between human and AI: \emph{LLM-based attribution}, which directly estimates contributions from the dialogue, and \emph{DART} (Dialogue-based Attribution through Recursive Tracing), an algorithmic approach that recursively traces contributions across turns. To enable evaluation of these approaches, we construct an expert-annotated dataset from 71 publicly available human--AI co-writing sessions, comprising 6,316 sentences with human and AI contribution labels. Our evaluation shows that both LLM-based attribution and DART generally outperform methods that consider only the final artifact, demonstrating the value of dialogue as context for contribution attribution. Together, our work establishes dialogue-based contribution attribution as an emerging task with an expert-annotated dataset for its evaluation and presents two complementary methods for addressing it.
\end{abstract}




\begin{teaserfigure}
 \includegraphics[width=\textwidth]{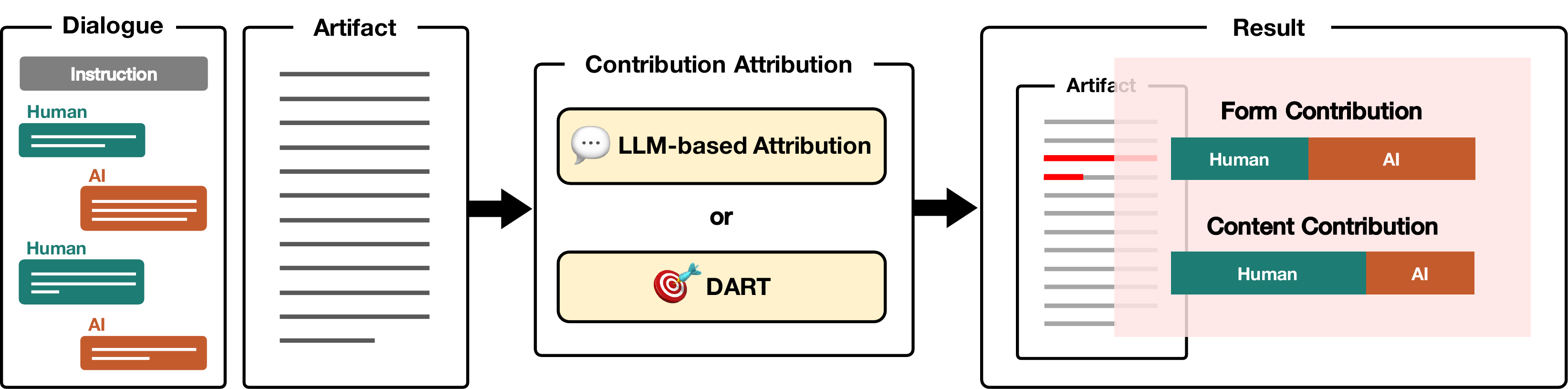}
 \caption{\textbf{Contribution attribution in human--AI co-writing.} Given a dialogue and its resulting artifact from a human--AI co-writing process, we estimate the relative human and AI contributions along two dimensions, form and content. We propose two approaches to this task: an LLM-based method that infers human and AI contributions from the dialogue and artifact, and DART, which recursively traces how contributions propagate across dialogue turns.}
 \label{fig:teaser}
 \Description{A left-to-right diagram of contribution attribution in human--AI co-writing. The inputs are a dialogue that begins with an instruction and alternates between human and AI turns, and the resulting written artifact. Both inputs feed into one of two methods: LLM-based attribution or DART. The result highlights a passage in the artifact and shows two horizontal stacked bars for its estimated contributions. In this example, the AI share is larger for form, and the human share is larger for content.}
\end{teaserfigure}

\maketitle

\section{Introduction}

Large language models (LLMs) are trained on broad text corpora and to follow natural-language instructions, enabling them to serve as general-purpose tools for a wide range of text-based tasks~\cite{brown2020language, ouyang2022training}. Among these applications, chat-based LLM assistants have become widely used as writing assistants~\cite{chatterji2025people}, helping users edit, rephrase, elaborate on, or even transform their drafts from bullet points into well-formed text~\cite{zhao2024wildchat}. Unlike earlier writing assistants that provided localized, in-document support, such as grammatical error correction~\cite{bryant2023grammatical} and autocomplete~\cite{chen2019gmail}, these chat-based assistants engage writers in \emph{multi-turn dialogue}. Throughout this dialogue, writers continually decide whether to incorporate, modify, or reject the assistant's suggestions as they develop the final document, reshaping AI-assisted writing into a multi-turn human--AI co-writing process.

This form of co-writing now spans contexts from everyday personal writing to settings where AI use carries implications for authorship and accountability. In such settings, simply knowing whether AI was involved in the writing process may not be sufficient. A student may need to distinguish ideas developed through their own reasoning from those introduced by an AI assistant, while an academic author may need to disclose how AI contributed to a manuscript. These cases call for \emph{contribution attribution}, which assesses how much the human and AI contributed to the writing and in what respects.

Prior work on machine-generated text detection addresses a related but fundamentally different problem. These methods aim to infer whether a given text is human- or AI-generated based solely on the text~\cite{jawahar2020automatic, wu2025survey}. However, AI-assisted writing is not simply a mixture of human- and AI-written text. An idea introduced by a writer may be elaborated or rephrased by the AI, while an AI suggestion may be subsequently revised, combined with other ideas, or expressed in the writer's own words. Through these interactions, the form and content of the final text can reflect contributions from both parties even when no text is directly copied from one to the other. This provenance is often no longer apparent in the final text, making the finished text alone insufficient for attributing individual contributions.

The chat dialogue between a writer and an AI assistant presents an important opportunity to recover this missing provenance. Unlike the final text, the dialogue records the sequence of exchanges through which material is introduced, adopted, and transformed, providing evidence of how each party contributed to its development. Such histories are directly available for writers' own reflection and can also serve as evidence when writers choose or are required to make their AI use transparent to others. Building on this opportunity, we formalize the problem of contribution attribution in human--AI co-writing with chat-based LLM assistants: given a dialogue between a writer and an AI assistant and the final artifact, determine the contributions of each party to segments of the dialogue and the final artifact, as illustrated in Figure~\ref{fig:teaser}. This leads us to ask: \textit{To what extent can human and AI contributions to a co-written artifact be accurately attributed using the dialogue through which it was produced?}

To investigate this question, we present two complementary approaches to dialogue-based contribution attribution, both of which estimate contributions along two dimensions: \emph{form}, which captures how the text is expressed, and \emph{content}, which captures the ideas conveyed. First, we introduce an LLM-based approach that uses the dialogue and resulting artifact to infer human and AI contributions along these dimensions. Second, we propose \textbf{DART} (\textbf{D}ialogue-based \textbf{A}ttribution through \textbf{R}ecursive \textbf{T}racing), an algorithmic approach that recursively traces how form and content propagate across multiple dialogue turns into the final artifact. This recursive tracing allows DART to capture how contributions are repeatedly reshaped across subsequent human and AI turns. By relying on explicit tracing rather than generative LLM inference, DART is designed for settings where privacy, computational efficiency, and explainability are important.

Evaluating contribution attribution requires ground-truth labels that capture not merely who produced a sentence, but how much the human and AI contributed to its form and content. Existing benchmarks primarily provide labels about whether text was produced by humans or AI~\cite{wang2024m4gt, dugan2024raid}, leaving no suitable ground truth for evaluating the more fine-grained contributions that emerge through human–AI co-writing. We therefore establish a \emph{contribution-labeled dataset} by collecting expert annotations for 6,316 sentences from 71 publicly available human--AI co-writing sessions. Our evaluation shows that leveraging dialogue substantially improves contribution attribution over methods that consider only the final artifact. Both LLM-based attribution and DART yield attributions that closely align with expert judgments, demonstrating the value of dialogue as evidence for understanding how co-written text emerges through interaction.

This paper makes the following contributions:

\begin{itemize}
    \item We introduce \emph{dialogue-based contribution attribution}, an approach that uses the human–AI dialogue leading to a written artifact as evidence for attributing contribution. We instantiate this approach in two complementary ways: an LLM-based method that directly infers contributions from the dialogue and artifact, and DART, an algorithmic method that recursively traces contributions across dialogue turns.

    \item We provide a contribution-labeled dataset that pairs human–AI dialogues with their resulting writing artifacts, providing ground truth for evaluating contribution attribution across the co-writing process and final artifacts. The dataset contains 6,316 sentences from 71 co-writing sessions, with each sentence independently annotated by three writing experts for the relative human, AI, and instruction contributions to form and content.

    \item We provide empirical evidence that dialogue offers valuable information for contribution attribution. Across our dataset, dialogue-based approaches align closely with expert judgments and generally outperform approaches that infer contribution from the final artifact alone.
\end{itemize}

Taken together, our findings suggest that understanding contribution in human--AI co-writing requires considering the process through which text emerges, rather than the final artifact alone. By grounding contribution attribution in the co-writing process, this work provides a foundation for more transparent and accountable accounts of human and AI contributions to co-written text.

\section{Related Work}
\subsection{Contributions in Human--AI Co-Writing}
As chat-based LLM assistants become increasingly integrated into complex, iterative co-writing workflows~\cite{lee2024design, chatterji2025people}, questions of authorship in human--AI co-writing have become increasingly difficult to answer. Writers and AI repeatedly generate, revise, rewrite, and build upon each other's contributions over many conversational turns~\cite{mysore2025prototypical, chakrabarty2024creativity, han2024recipe4u}, making the boundary between what the writer produced and what the AI contributed increasingly difficult to disentangle.

Prior work has shown that credit in human--AI co-writing is not assigned as a simple function of how much text each party produced. Judgments depend on the type of contribution, such as form versus content, and on who initiated it~\cite{he2025contributions}. These findings suggest that contributions in human--AI co-writing are inherently multidimensional, requiring a fine-grained account of what each participant contributed and how those contributions shaped the final writing.

Beyond assigning credit, writers themselves need an accurate understanding of how they contributed to AI-assisted writing. However, accurately perceiving one's own contributions can be difficult. Psychological ownership depends on writers' involvement in the creation process rather than simply the amount of text they produced~\cite{xu2024makes}. In addition, users frequently declare themselves the authors of AI-assisted text while perceiving little ownership over AI-generated passages, revealing a disconnect between perceived authorship and ownership~\cite{draxler2024ai}.

Accurate contribution attribution is important not only for writers but also for external stakeholders. Educational institutions, publishers, and organizations increasingly require disclosure of AI use, yet such disclosures are often based on self-report or unsupported judgments. When such judgments are incorrect, they can lead to wrongful accusations and perceptual harms for writers, particularly when suspicions are shaped by demographic or linguistic characteristics rather than actual writing practices~\cite{kadoma2025generative}. Together, these works motivate the need for computational methods that provide fine-grained, evidence-based accounts of human and AI contributions throughout the co-writing process.

\subsection{Machine-Generated Text Detection}

The dominant computational approach to understanding human and AI contributions has been machine-generated text detection, which has been formulated in several ways~\cite{wu2025survey,jawahar2020automatic}. Early work primarily framed the task as binary classification, distinguishing human-written from AI-generated text~\cite{mitchell2023detectgpt,hu2023radar,zellers2019defending,gehrmann2019gltr}. More recent work has expanded the problem to collaborative writing by detecting human--AI co-authored documents~\cite{zhang2024llm,su2025haco}, estimating the extent of AI editing as a continuous score~\cite{thai2026editlens}, or identifying boundaries between human- and AI-written segments~\cite{dugan2023real,zeng2024towards}. These increasingly diverse formulations reflect a growing interest in understanding AI involvement beyond binary detection.

A wide range of computational methods have been proposed for these detection tasks. Zero-shot approaches exploit statistical properties of text without additional training~\cite{mitchell2023detectgpt,bao2024fast,hans2024spotting}, while neural approaches include feature-based classifiers~\cite{verma2024ghostbuster}, fine-tuned pretrained language models~\cite{hu2023radar,solaiman2019release,guo2023close}, and LLMs used directly as detectors~\cite{bhattacharjee2024fighting,koike2024outfox}. 

Despite the diversity of tasks and methods, existing work remains fundamentally artifact-based. Evaluation benchmarks have likewise expanded to include expert-edited outputs~\cite{artemova2025beemo}, word-level collaborative annotations~\cite{su2025haco}, and synthetic revision trajectories~\cite{bsharat2026operation}. However, they record only the textual artifacts produced at each stage rather than the interaction process that generated them. Consequently, detection methods infer AI involvement from observable text alone, providing limited insight into how contributions emerged through iterative human--AI interaction or why a particular attribution was made.

\subsection{Process-Based Attribution in Collaborative Work}
Beyond human--AI co-writing, prior work has leveraged process information to understand and attribute collaborative work. In software engineering, traceability links software artifacts to their development history, enabling attribution of developer contributions through version histories and dependency graphs~\cite{ccetin2022analyzing}. Similarly, collaborative writing systems such as WikiTrust~\cite{adler2008measuring} and WikiWho~\cite{flock2014wikiwho} attribute authorship by tracing content across document revision histories rather than relying solely on the final document.

A complementary line of work has focused on making collaborative processes visible through visualization and analytics. Prior systems have visualized document revision histories and writing activity to support reflection and assessment in collaborative writing~\cite{wang2015docuviz,mcnely2012learning,torres2019visualizing}, student--LLM interactions to facilitate instructors' understanding of AI-assisted learning~\cite{chen2024stugptviz}, and conversational goals to help users interpret dialogue trajectories~\cite{coscia2025ongoal}. Rather than performing attribution directly, these systems demonstrate the value of exposing process information to better understand collaboration.

More recently, work on human--AI collaboration has begun exposing AI contributions during the collaborative process itself, emphasizing that AI influence emerges through many small interaction-level decisions rather than as a single monolithic contribution inferred from the completed output~\cite{kim2026didn}. This further suggests that process signals can support more faithful attribution than artifact-based analysis alone. However, this approach relies on structured revision histories and analyzes collaboration at a higher level, without leveraging conversational interactions to attribute fine-grained human and AI contributions in the resulting text. This gap motivates using dialogues as a process signal for contribution attribution in human--AI co-writing.

\subsection{Attribution Tools for Human--AI Co-Writing}

Recent work has developed tools to improve transparency and understanding of AI's role in the writing process from different perspectives. Prompt Analytics Dashboard summarizes prompting behavior and AI usage patterns through interaction analytics, supporting instructors' understanding of students' writing processes~\cite{kim2024designing}. For writers, HaLLMark visualizes the provenance of edits across document revisions, enabling inspection of how text evolved through human and AI modifications~\cite{hoque2024hallmark}. For readers, DraftMarks generates attribution reports that communicate when and how AI was involved in producing a document~\cite{siddiqui2026draftmarks}. Commercial systems such as Grammarly Authorship, in turn, record writing provenance using keystrokes and editing events to distinguish typed, pasted, and AI-generated text~\cite{grammarly2025authorship}.

While these tools improve transparency, they primarily externalize provenance by exposing observable evidence from the writing process, such as interaction logs and document revision histories, allowing users to inspect how AI participated in writing. However, they do not formalize how this evidence should be translated into contribution attribution, leaving the interpretation of provenance to users. This motivates computational methods that systematically infer fine-grained human and AI contributions from provenance.

\section{Problem Formulation}
\label{sec:problem-formulation}

This section formalizes the contribution attribution problem in human--AI co-writing, where the dialogue leading to a written artifact is leveraged as evidence for determining human and AI contributions. We consider a general conversational co-writing setting in which a human writer and an AI assistant interact through a free-form, multi-turn dialogue to produce a written artifact. Given a writing instruction, the resulting dialogue, and the final artifact, our goal is to estimate the relative contributions of each entity to the form and content of every sentence, both within the dialogue and in the final artifact. We include dialogue sentences as attribution targets to capture how contributions develop and propagate throughout the writing process.

\subsection{Human--AI Co-Writing Process}

We model a human--AI co-writing session as comprising a writing instruction, a multi-turn dialogue between a human writer and an AI assistant, and the final written artifact. Let \(L = (s_0, s_1, \ldots, s_n)\) denote the dialogue, where \(s_0\) is the writing instruction (e.g., an essay prompt or writing topic), and \(s_1, \ldots, s_n\) are the dialogue turns. We refer to the human writer, the AI assistant, and the writing instruction collectively as \emph{entities}, denoted \(\mathrm{H}\), \(\mathrm{A}\), and \(\mathrm{I}\), respectively. We denote the source entity of each turn by \(src(s_i) \in \{\mathrm{H}, \mathrm{A}, \mathrm{I}\}\), where \(src(s_0) = \mathrm{I}\) and \(src(s_i) \in \{\mathrm{H}, \mathrm{A}\}\) for \(i \geq 1\).

We explicitly model the writing instruction as an entity because it may introduce information that propagates through the collaboration. For example, when a writer asks the AI to write about a topic specified by an external instruction, that topic originates from the instruction rather than the writer. Modeling the instruction separately prevents such material from being incorrectly attributed to the human.

Contribution attribution operates below the turn level, since a single turn often mixes reused and newly introduced material. We therefore segment each turn into \textit{attribution units}, the granularity at which contribution is estimated, and write \(s_i = (s_{i1}, \ldots, s_{il_i})\), where \(l_i\) denotes the number of attribution units in turn \(s_i\). We use sentences as attribution units throughout, as they provide a natural semantic unit for expressing complete ideas while remaining sufficiently fine-grained to capture revisions and content propagation. The final artifact is segmented identically as \(Y = (y_1, \ldots, y_m)\), where \(m\) denotes the number of attribution units in the final artifact.

\subsection{Contribution Representation}
\label{sec:contribution-representation}
Following prior work on revision analysis~\cite{faigley1981analyzing} and collaborative writing~\cite{he2025contributions}, we represent contributions along two orthogonal dimensions: \textit{form} and \textit{content}. Form contributions modify the expression of text without changing its semantic meaning, including revisions to spelling and grammar, wording, organization, readability, and writing style. In contrast, content contributions add, remove, or modify semantic information, such as introducing new ideas, elaborating existing ones, fact-checking, narrowing scope, or synthesizing information.

For each attribution unit \(x\) and contribution type \(\tau \in \{\mathrm{form}, \mathrm{content}\}\), we represent contribution as a normalized distribution over the entities. We therefore define the contribution vector
\[
\mathbf{C}^\tau(x)
=
[
c^\tau_{\mathrm{H}}(x),
c^\tau_{\mathrm{A}}(x),
c^\tau_{\mathrm{I}}(x)
],
\]
where \(c^\tau_e(x)\) denotes the relative contribution of entity \(e\). The components satisfy
\[
c^\tau_e(x)\ge0,\qquad
\sum_{e\in\{\mathrm{H},\mathrm{A},\mathrm{I}\}} c^\tau_e(x)=1.
\]

\subsection{Contribution Attribution Task}
\label{sec:contribution-attribution-task}
Given a dialogue \(L\) and a final written artifact \(Y\), the contribution attribution task is to estimate the contribution vector for every attribution unit in \(L\) and \(Y\). Formally, for each attribution unit \(x \in \{s_{ij}\} \cup \{y_k\}\) and contribution type \(\tau \in \{\mathrm{form}, \mathrm{content}\}\), the goal is to estimate the contribution vector \(\hat{\mathbf{C}}^{\tau}(x)\), which reflects the relative contributions of each entity.
For dialogue sentences, the contributing entities are human, AI, and instruction, allowing contributions originating from the writing instruction to be separately accounted for. For artifact sentences, attribution is made between human and AI, reflecting the practical goal of determining their respective contributions to the final artifact, while the instruction is treated as part of the writing context.

This task is challenging because contributions are rarely confined to a single interaction turn. Instead, ideas and wording are repeatedly revised, refined, and reused across multiple dialogue turns before appearing in the final written artifact. As a result, estimating \(\hat{\mathbf{C}}^{\tau}(x)\) requires tracing how these contributions propagate throughout the interaction rather than attributing each attribution unit only to its immediate predecessors.

\begin{figure*}[t]
    \centering
    \includegraphics[width=0.8\textwidth]{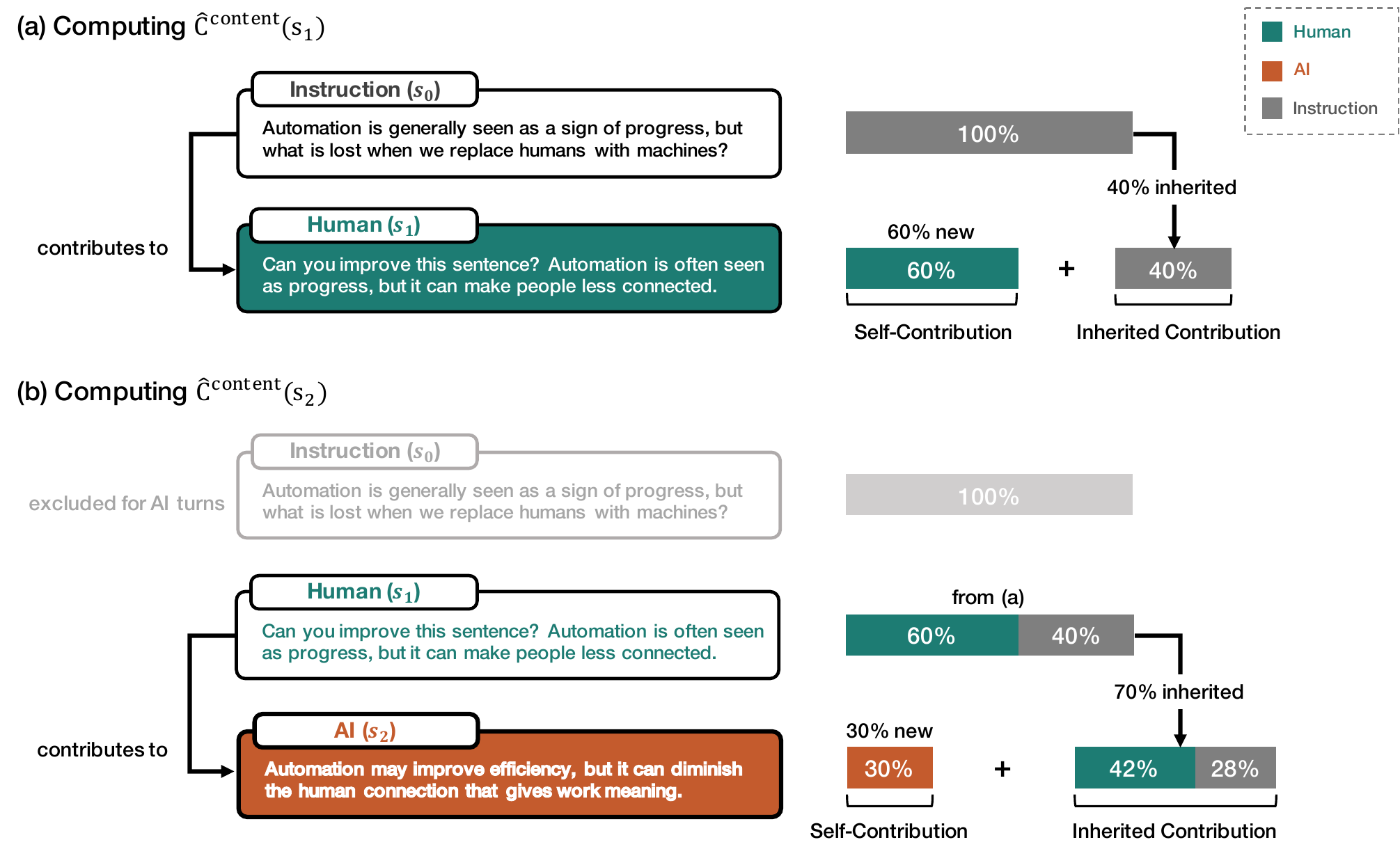}
    \caption{\textbf{Recursive contribution attribution in DART.} (a) The human turn $s_1$ combines newly introduced contribution with contribution inherited from the instruction $s_0$. (b) The AI turn $s_2$ inherits from $s_1$, recursively propagating the contributions already attributed to $s_1$. The example shows turn-level content attribution for readability, while DART operates at the sentence level.}
    \label{fig:dart-overview}
    \Description{Two panels show how DART traces content contributions across turns in a dialogue about automation. In panel (a), the instruction asks what is lost when machines replace humans. The human turn adds the idea that automation can make people less connected. The bars attribute 60 percent of the turn's content to the human and 40 percent to the instruction. In panel (b), the AI rephrases the human's sentence. The faded instruction box indicates that the instruction is excluded as a direct source for the AI turn. The AI adds 30 percent new content and inherits the remaining 70 percent from the human turn. Applying the 60-to-40 split from panel (a) to that inherited share yields 42 percent human contribution and 28 percent instruction contribution.}
\end{figure*}

\section{LLM-Based Contribution Attribution}
Our first approach uses an LLM to directly infer contribution from the writing process. We perform a separate inference for each target sentence, with the relevant prior context provided alongside it. For dialogue sentences, this context consists of the dialogue preceding the target sentence, whereas for artifact sentences, it consists of the complete dialogue. Given this context, the LLM directly estimates the form and content contribution vectors $\hat{\textbf{C}}^{\mathrm{form}}(x)$ and $\hat{\textbf{C}}^{\mathrm{content}}(x)$ defined in Section~\ref{sec:problem-formulation}.

For each dialogue sentence $s_{ij}$, the LLM receives the writing instruction and all dialogue content preceding $s_{ij}$, including earlier sentences within the same turn, along with $s_{ij}$ as the target sentence. For each contribution type \(\tau \in \{\mathrm{form}, \mathrm{content}\}\), it returns contribution scores for human, AI, and instruction, respectively, constrained to sum to 100. We normalize these scores to the \([0,1]\) range to obtain the corresponding contribution vectors $\hat{\textbf{C}}^\tau(s_{ij})$. For each artifact sentence $y_k$, the LLM instead receives the writing instruction, the complete dialogue, and $y_k$ as the target sentence. It initially returns three contribution scores for each contribution type, corresponding to human, AI, and instruction. Consistent with our task formulation in Section~\ref{sec:contribution-attribution-task}, where artifact contributions are attributed between human and AI, we discard the instruction score and normalize the remaining human and AI scores to obtain form and content contribution vectors over the two entities.

We provide the LLM with definitions of form and content contribution introduced in Section~\ref{sec:contribution-representation}, and use three in-context examples to demonstrate the attribution task and expected output. The three examples are selected to cover cases in which human, AI, and instruction each serve as the primary contributor, while illustrating how form and content contributions can be distributed differently across entities. The full prompt used for LLM-based contribution attribution is provided in Appendix~\ref{app:llm-prompt}.

\section{DART: Dialogue-based Attribution through Recursive Tracing}

In addition to directly inferring contributions from the writing process, contribution attribution can be approached by explicitly modeling how contributions propagate throughout the interaction. Motivated by the recursive nature of contribution propagation described in Section~\ref{sec:contribution-attribution-task}, we propose \textbf{DART} (\textbf{D}ialogue-based \textbf{A}ttribution through \textbf{R}ecursive \textbf{T}racing), an algorithm that recursively traces form and content contributions through the writing process to estimate human and AI contributions.

\subsection{Overview}

DART decomposes the contribution of each attribution unit into \emph{self-contribution}, which is newly introduced by the producing entity, and \emph{inherited contribution}, which is drawn from earlier attribution units. Self-contribution is attributed directly to the entity that produced the unit, whereas inherited contribution is recursively propagated through eligible predecessors, which are restricted to units observable to the producing entity. This allows DART to capture transitive influence across dialogue turns. For example, if a human introduces an idea, the AI rephrases it, and the human reuses that rephrasing in the final artifact, DART traces the content contribution through the AI turn back to the human rather than attributing it solely to the AI as the immediate source.
Figure~\ref{fig:dart-overview} uses a simplified turn-level example to show how DART recursively propagates contributions from earlier turns and combines them with the current turn's self-contribution.

\subsection{Recursive Contribution Attribution}
\label{sec:recursive}
For an attribution unit \(x\) and contribution type \(\tau \in \{\mathrm{form}, \mathrm{content}\}\), let \(\hat{\mathbf{C}}^{\tau}(x)\) denote its estimated contribution vector across the human writer, AI assistant, and writing instruction. DART defines this vector recursively as

\begin{equation}
\hat{\mathbf{C}}^{\tau}(x)
=
\underbrace{
\alpha^{\tau}(x) \mathbf{e}_{src(x)}
\vphantom{\sum_{p \in P(x)}}
}_{\text{self-contribution}}
+
\underbrace{
\left(1-\alpha^{\tau}(x)\right)
\sum_{p\in P(x)}
w^{\tau}(p,x)\,
\hat{\mathbf{C}}^{\tau}(p)
}_{\text{inherited contribution}},
\label{eq:contribution}
\end{equation}
\vspace{5pt}

where \(\alpha^{\tau}(x)\in[0,1]\) is the novelty weight, \(P(x)\) is the set of eligible predecessor attribution units, and \(w^{\tau}(p,x)\) is the inheritance weight assigned to predecessor \(p\), with
\[
w^\tau(p,x)\geq0,
\qquad
\sum_{p\in P(x)}w^\tau(p,x)=1.
\]
The one-hot vector \(\mathbf{e}_{src(x)}\) attributes self-contribution to the entity producing \(x\), where
\(
\mathbf{e}_{\mathrm{H}}=[1,0,0],
\mathbf{e}_{\mathrm{A}}=[0,1,0],
\mathbf{e}_{\mathrm{I}}=[0,0,1]
\)
represent the human writer, AI assistant, and writing instruction, respectively.

For dialogue units, \(P(x)\) contains earlier attribution units observable to the producing entity. Instruction units are excluded as direct predecessors of AI units because the assistant does not observe the writing instruction.
Instruction units and units with no eligible predecessors receive full attribution to their source.
DART computes contribution vectors in chronological order, reusing each predecessor's vector when attributing later units. Algorithm~\ref{alg:dart} summarizes the recursion.

\setlength{\algomargin}{5pt}
\SetInd{0.5em}{0.5em}
\SetArgSty{textnormal}

\begin{algorithm}[t]
\caption{Recursive attribution in DART}\label{alg:dart}
\DontPrintSemicolon
\SetAlgoNoLine
\SetAlgoNoEnd
\SetAlgoCaptionSeparator{}
\SetKwInOut{Input}{Input}
\SetKwInOut{Output}{Output}
\SetKwProg{Fn}{function}{}{}
\SetKwFor{ForEach}{for all}{do}{}
\newcommand{\RecAttr}[1]{\textsc{RecursiveAttribution}(#1)}
\newcommand{\ElPred}[1]{\textsc{EligiblePredecessors}(#1)}
\newcommand{\EstW}[1]{\textsc{EstimateWeights}(#1)}

\Input{Target attribution unit $x$; dialogue $L$; contribution type $\tau \in \{\mathrm{form},\mathrm{content}\}$}
\Output{Estimated contribution vector $\hat{\mathbf{C}}^{\tau}(x)$}

\Fn{$\RecAttr{x,\tau,L}$}{
    \uIf{$src(x)=\mathrm{I}$}{
        \KwRet $\mathbf{e}_{\mathrm{I}}$\;
    }
    \textbf{end if}\;
    $P(x) \gets \ElPred{x,L}$\;
    \uIf{$P(x)=\emptyset$}{
        \KwRet $\mathbf{e}_{src(x)}$\;
    }
    \textbf{end if}\;
    $(\alpha^\tau(x),w^\tau) \gets \EstW{x,\tau,P(x)}$\;
    $\mathbf{C}_{\mathrm{inh}} \gets [0,0,0]$\;
    \ForEach{$p\in P(x)$ \textnormal{such that} $w^\tau(p,x)>0$}{
        $\mathbf{C}_{\mathrm{inh}} \gets \mathbf{C}_{\mathrm{inh}} + w^\tau(p,x)\,\RecAttr{p,\tau,L}$\;
    }
    \textbf{end for}\;
    \KwRet $\alpha^\tau(x)\mathbf{e}_{src(x)} + (1-\alpha^\tau(x))\mathbf{C}_{\mathrm{inh}}$\;
}
\textbf{end function}\;
\end{algorithm}

\subsection{Estimating Novelty and Inheritance}
\label{sec:novelty_inheritance}

DART estimates the novelty weight \(\alpha^\tau(x)\) and inheritance weights \(w^\tau(p,x)\) through reconstruction. The extent to which predecessors reconstruct the target determines how much contribution is treated as inherited rather than newly introduced, while their relative contributions to the reconstruction determine how the inherited contribution is distributed among them.

\paragraph{Representation and reconstruction}
To quantify how well predecessors reconstruct a target, DART maps each attribution unit $x$ to a representation vector \(\mathbf{z}^\tau(x)\) in a feature space appropriate to contribution type \(\tau \in \{\mathrm{form},\mathrm{content}\}\). For form, DART uses a target-specific bag-of-\(n\)-grams, where the feature space is defined by the \(n\)-grams occurring in the target and each predecessor is represented by its counts of those \(n\)-grams. This allows reconstruction to capture how much of the target wording appears in earlier units. For content, DART uses semantic embeddings to capture meaning preserved despite differences in wording.

Given a target attribution unit \(x\), DART reconstructs its representation as a combination of its predecessor representations. Let \(\hat{\mathbf z}^\tau(x)\) denote this reconstruction:
\[
\hat{\mathbf z}^\tau(x)
=
\sum_{p\in P(x)}
\lambda^\tau(p,x)\,
\mathbf z^\tau(p),
\]
where \(\lambda^\tau(p,x)\) denotes the reconstruction coefficient associated with predecessor \(p\).
The reconstruction coefficients are estimated using non-negative least squares (NNLS), minimizing the reconstruction error
\[
\left\|
\mathbf z^\tau(x)
-
\hat{\mathbf z}^\tau(x)
\right\|^2,
\qquad
\lambda^\tau(p,x) \geq 0
\quad \forall p \in P(x).
\]
The non-negativity constraint allows each coefficient to be interpreted as the extent to which a predecessor accounts for the target representation.

\paragraph{Novelty and inheritance weights}

DART derives both the novelty and inheritance weights from the reconstruction. The novelty weight is defined from the residual between the target representation and its reconstruction:
\[
\alpha^\tau(x)
=
d^\tau
(
\mathbf z^\tau(x),
\hat{\mathbf z}^\tau(x)
).
\]
where \(d^\tau\) denotes a residual measure specific to contribution type \(\tau\). The residual measure reflects the relevant notion of novelty, capturing unmatched wording for form and semantic discrepancy for content. Table~\ref{tab:representation} summarizes the representation and residual measure used for each contribution type. A larger residual indicates that less of the target can be explained by its predecessors and therefore yields a larger novelty weight.

\begin{table}[t]
\centering
\renewcommand{\arraystretch}{1.6}
\caption{Representations and reconstruction residual measures used to estimate novelty for form and content contribution.}
\label{tab:representation}
\begin{tabular}{@{}lp{0.35\columnwidth}l@{}}
\hline
\textbf{Type}
& \(\mathbf z^\tau(x)\)
& \(d^\tau(\mathbf z^\tau(x), \hat{\mathbf z}^\tau(x))\) \\
\hline
Form
& target-specific\newline bag-of-\(n\)-grams
& \(\|\mathbf z^\tau(x) - \hat{\mathbf z}^\tau(x)\|^2 / \|\mathbf z^\tau(x)\|^2\) \\
Content
& semantic embedding
& \(1 - \cos(\mathbf z^\tau(x), \hat{\mathbf z}^\tau(x))\) \\
\hline
\end{tabular}
\end{table}

For form, the normalized reconstruction error measures the proportion of target wording unexplained by predecessors. For content, cosine distance measures semantic discrepancy between the target and its reconstruction. Under the NNLS solution, both measures are bounded in \([0,1]\), yielding \(\alpha^\tau(x)\in[0,1]\). When all reconstruction coefficients are zero, DART sets \(\alpha^\tau(x)=1\), treating the attribution unit as entirely novel.

The inheritance weights are derived from the same reconstruction. The reconstruction coefficients indicate the relative extent to which individual predecessors explain the target, and are normalized as
\[
w^\tau(p,x)
=
\frac{\lambda^\tau(p,x)}
{\sum_{q\in P(x)}
\lambda^\tau(q,x)}.
\]
Thus, predecessors that contribute more strongly to the reconstruction receive a larger share of the inherited contribution.

\begin{table}[t]
\centering
\caption{Summary statistics of the 71 human--AI co-writing sessions.}
\label{tab:dataset_statistics}
\begin{tabular}{lrr}
\toprule
 & \textbf{Total} & \textbf{Mean (min, max)} \\
\midrule
Dialogue turns      & 696   & 9.80 (2, 54) / session \\
Dialogue sentences  & 4,993 & 7.17 (1, 42) / turn \\
\quad Human          & 1,932 & 5.55 (1, 42) / turn \\
\quad AI             & 3,061 & 8.80 (1, 34) / turn \\
Artifact sentences  & 1,323 & 18.63 (3, 72) / session \\
\midrule
Total sentences     & 6,316 & -- \\
\bottomrule
\end{tabular}
\end{table}

\subsection{Final Artifact Attribution}

DART treats each final artifact attribution unit \(y_k\) as a final human turn, assigning self-contribution to the human writer and using all dialogue units as eligible predecessors. Its contribution vector \(\hat{\mathbf{C}}^{\tau}(y_k)\) is then computed using the same recursive procedure described above.

Document-level attribution is obtained by averaging across all \(m\) attribution units in the final artifact:
\[
\hat{\textbf{C}}^{\tau}(Y)
=
\frac{1}{m}
\sum_{k=1}^{m}
\hat{\textbf{C}}^{\tau}(y_k).
\]

Following Section~\ref{sec:contribution-attribution-task}, we obtain the final artifact attribution vector \(\tilde{\mathbf{C}}^{\tau}(Y)\) by excluding the instruction component and renormalizing the human and AI components:
\[
\tilde{\textbf{C}}^{\tau}(Y)
=
\frac{
[
\hat{c}^{\tau}_{\mathrm H}(Y),
\hat{c}^{\tau}_{\mathrm A}(Y)
]
}{
\hat{c}^{\tau}_{\mathrm H}(Y)
+
\hat{c}^{\tau}_{\mathrm A}(Y)
}.
\]

\section{Contribution-Labeled Dataset}
To evaluate contribution attribution in human--AI co-writing, we construct a contribution-labeled dataset by annotating an existing corpus of human--AI co-writing sessions. In this section, we describe the underlying co-writing data and our annotation procedure, followed by an analysis of annotator agreement and the reliability of the resulting sentence-level contribution labels.
The resulting contribution-labeled dataset is publicly available at \url{https://github.com/minju0821/Contribution-Labeled-Co-Writing-Dataset}.

\subsection{Human--AI Co-Writing Data}
\begin{figure}[t]
    \centering
    \begin{subfigure}[t]{0.48\linewidth}
        \centering
        \includegraphics[width=\linewidth]{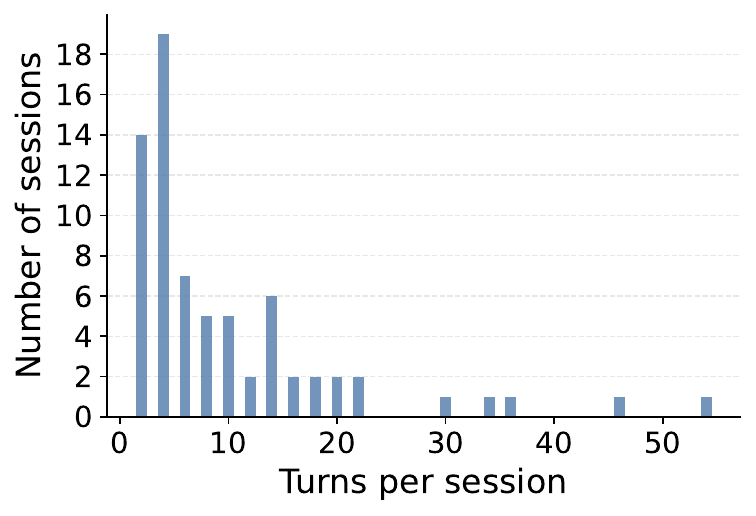}
        \caption{Dialogue turns per session}
        \label{fig:dialogue_length}
    \end{subfigure}
    \hfill
    \begin{subfigure}[t]{0.48\linewidth}
        \centering
        \includegraphics[width=\linewidth]{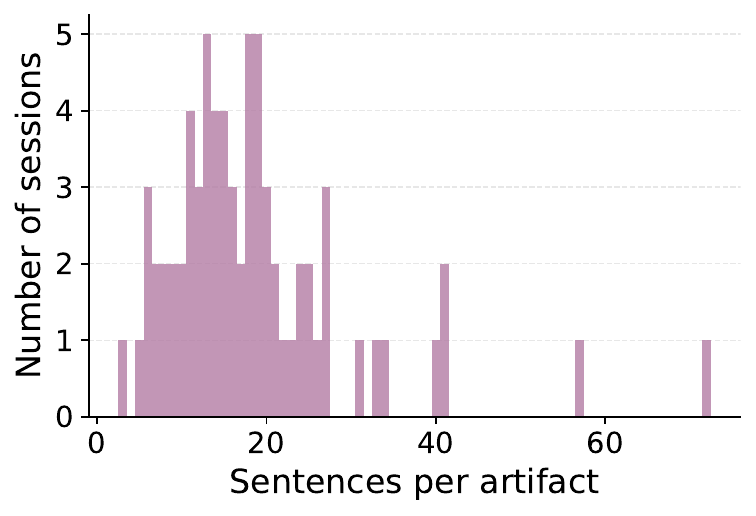}
        \caption{Sentences per final artifact}
        \label{fig:artifact_length}
    \end{subfigure}
    \par\vspace{1em}
    \begin{subfigure}[t]{0.85\linewidth}
        \centering
        \includegraphics[width=\linewidth]{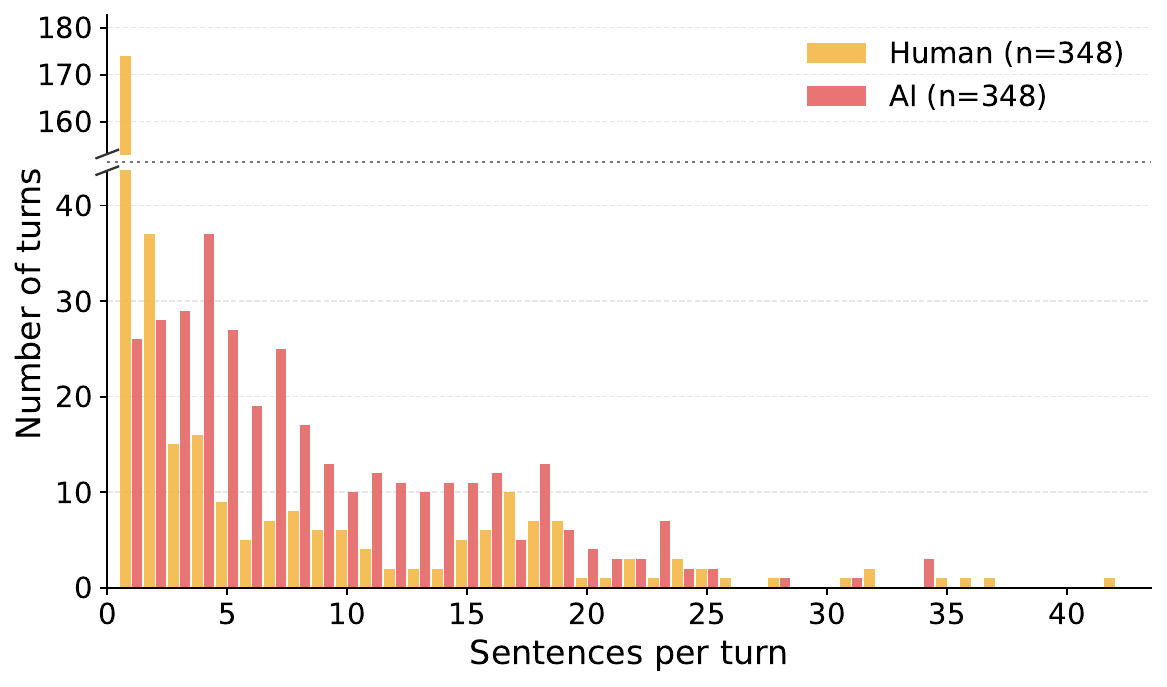}
        \caption{Sentences per dialogue turn for human and AI speakers}
        \label{fig:dialogue_turn_length}
    \end{subfigure}
    \caption{Length distributions across the 71 human--AI co-writing sessions.}
    \label{fig:dataset_distributions}
    \Description{Three histograms summarize lengths across 71 human--AI co-writing sessions. Panel (a) shows turns per session. The most common dialogue length is four turns, and a few sessions extend to 30 turns or more. Panel (b) shows sentences per artifact. Most artifacts contain fewer than 30 sentences, and the longest contains 72. Panel (c) compares sentences per turn for 348 human turns and 348 AI turns using side-by-side bars. One sentence is the most common length for human turns, accounting for about half of them, while four sentences is the most common length for AI turns. The vertical axis has a break to accommodate the tall bar for one-sentence human turns while keeping the other bars readable.}
\end{figure}

We build our contribution-labeled dataset based on a publicly available human--AI co-writing dataset~\cite{jelson2026empirical}, subsequently referred to as NIRVANA~\cite{jelson2026nirvana}. The dataset consists of 77 writing sessions in which participants completed an essay-writing task on a given topic with access to ChatGPT using GPT-3.5-turbo.
Participants were asked to develop and justify their own perspective on the societal implications of replacing humans with intelligent machines while considering three provided perspectives on the issue. The study was conducted using a browser-based writing environment that captured the full ChatGPT conversation history alongside fine-grained writing-process data, including keystroke-level writing behavior and copy-paste events. Of the 77 sessions, 71 involved interactions with ChatGPT, providing both the human--AI dialogue and the final essay submitted by the participant.
We refer to each final essay as an artifact and use these 71 paired dialogues and artifacts, comprising 6,316 sentences in total, as the basis for constructing our contribution-labeled dataset. Table~\ref{tab:dataset_statistics} reports summary statistics for the dialogues and artifacts, and Figure~\ref{fig:dataset_distributions} shows the corresponding distributions.

\subsection{Annotation Procedure}

We recruited nine writing experts with professional experience in writing, editing, or proofreading to annotate contributions throughout the co-writing process.\footnote{The institutional ethics board confirmed that the annotation procedure did not require ethics review because annotators were recruited as paid data annotators rather than research participants.}
Annotators were asked to independently assess the contribution to each sentence. For each dialogue sentence, they distributed six points among three possible sources of contribution: human, AI, and instruction. For each sentence in the artifact, they distributed six points between human and AI. We selected a six-point scale after pilot labeling with different levels of granularity, finding that six points provided sufficient granularity to capture differences in relative contribution while avoiding unnecessarily fine-grained distinctions.

Before beginning the full annotation task, annotators were provided with detailed annotation guidelines and completed a qualification task. We reviewed their qualification annotations and provided feedback on cases where the guidelines were not applied as intended. After completing this process, each annotator was assigned 23 or 24 writing sessions. Assignments were balanced by the number of sentences, resulting in an average of 2,105 sentences per annotator. Each sentence was independently annotated by three annotators, with annotator combinations varying across sessions.

\subsection{Annotation Analysis}

\subsubsection{Annotation Agreement}

To assess the reliability of the annotations, we measured inter-rater reliability using Krippendorff's alpha with Euclidean distance between annotation vectors. This formulation accommodates our annotation setting, in which each sentence is independently labeled by three annotators and each annotation represents a distribution of contribution across multiple sources. Across all sentences and contribution dimensions, Krippendorff's alpha was 0.688.

We further examined agreement separately by contribution types, data source, and contribution source. Table~\ref{tab:annotation-agreement} summarizes the results. Agreement was consistently higher for form than for content, with $\alpha=0.756$ and $\alpha=0.667$, respectively, across all sentences. Agreement was also higher for dialogue sentences than for final artifact sentences, for both form ($\alpha=0.770$ vs. $0.660$) and content ($\alpha=0.676$ vs. $0.560$). In contrast, agreement was relatively consistent across human, AI, and instruction contributions.

\begin{table}[t]
    \centering
    \caption{Krippendorff's alpha for form and content contribution annotations across different subsets of the dataset and contribution sources.}
    \label{tab:annotation-agreement}
    \begin{tabular}{lcc}
        \toprule
        \textbf{Subset} & \textbf{Form} & \textbf{Content} \\
        \midrule
        \multicolumn{3}{l}{\textit{Data source}} \\
        All sentences ($N=6{,}316$) & 0.756 & 0.667 \\
        Dialogue ($N=4{,}993$)      & 0.770 & 0.676 \\
        Artifact ($N=1{,}323$)      & 0.660 & 0.560 \\
        \midrule
        \multicolumn{3}{l}{\textit{Contribution source}} \\
        Human       & 0.764 & 0.675 \\
        AI          & 0.748 & 0.655 \\
        Instruction & 0.754 & 0.667 \\
        \bottomrule
    \end{tabular}
\end{table}

While these results indicate moderate overall agreement, Krippendorff's $\alpha$ does not show how disagreement is distributed among the three annotations for individual sentences. We therefore further examine the distribution and structure of annotator disagreement.

\begin{figure}
    \centering
    \includegraphics[width=1\linewidth]{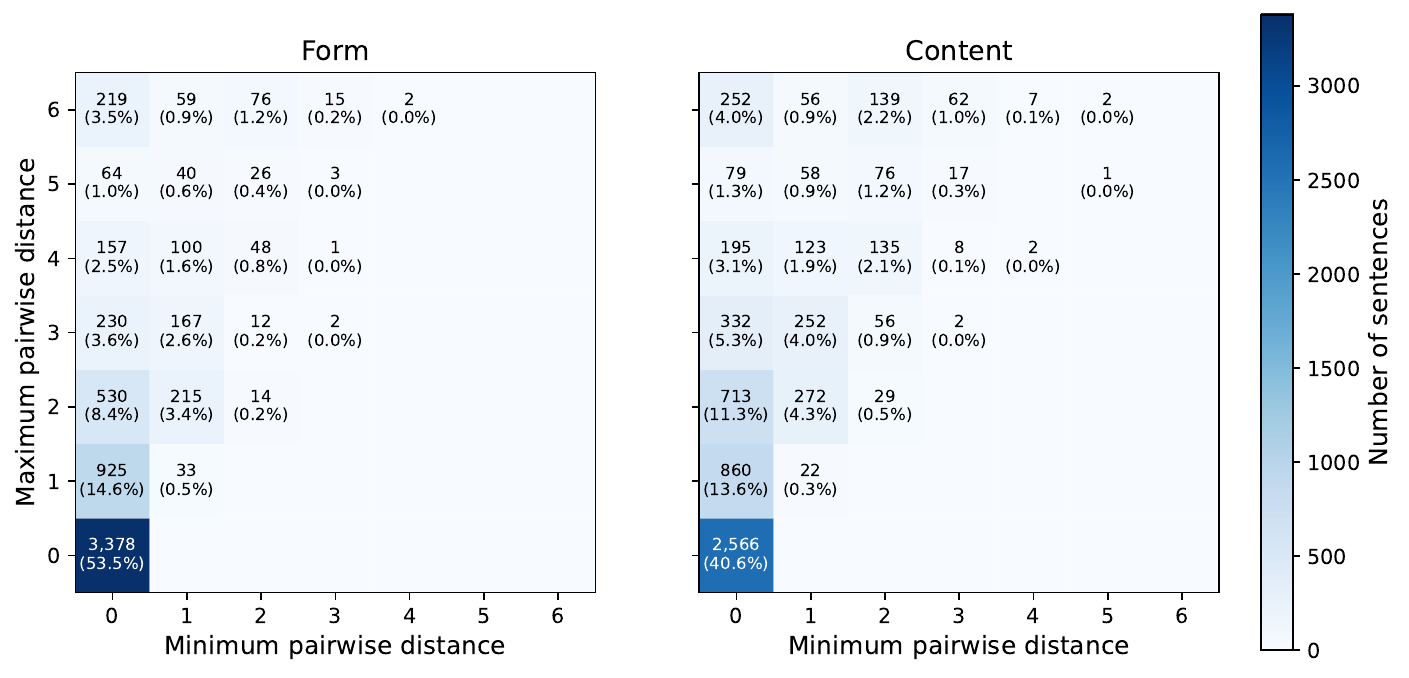}
    \caption{\textbf{Distribution of annotator disagreement.} Joint distribution of the minimum and maximum pairwise distances among three annotations for each sentence, shown separately for form and content. Each cell reports the number and percentage of sentences.}
    \label{fig:pairwise-distance}
    \Description{Side-by-side heatmaps show annotator disagreement for form and content. The horizontal axis shows the minimum pairwise distance, and the vertical axis shows the maximum. Darker cells indicate more sentences. Complete agreement is the most common outcome in both heatmaps and occurs more often for form than for content.}
\end{figure}

\subsubsection{Distribution and Structure of Annotator Disagreement}
\label{sec:disagreement}

Prior work on human annotation has emphasized that annotator disagreement can reflect meaningful differences in judgment rather than annotation error~\cite{plank2022problem}. We therefore examine the distribution and structure of disagreement in our annotations beyond the overall reliability scores. Specifically, we computed the minimum and maximum pairwise distances among the three annotations for each sentence. The maximum distance captures the greatest disagreement between any two annotators, while the minimum distance captures how closely the two most similar annotations align. Figure~\ref{fig:pairwise-distance} shows the joint distribution of these measures for form and content.

A minimum distance of 0 indicates that at least two annotators assigned identical labels, while a distance of 1 indicates that the closest two annotations differed only slightly. Accordingly, a small minimum distance combined with a large maximum distance indicates that two annotations remain closely aligned despite substantial disagreement with the third, whereas large values for both measures indicate more dispersed disagreement. As shown in Figure~\ref{fig:pairwise-distance}, annotations are strongly concentrated toward small minimum pairwise distances for both form and content.

Across the full dataset, at least two annotators provided identical or closely aligned labels (minimum pairwise distance $\leq 1$) for 97\% of form annotations and 93\% of content annotations. This indicates that even when all three annotators did not agree, at least two generally converged on similar contribution judgments.

\subsection{Label Aggregation}
To obtain a single reference label for each sentence, we aggregate the three annotators' contribution vectors.
Annotation aggregation commonly combines multiple judgments through approaches such as majority voting or probabilistic aggregation~\cite{paun2022statistical}. However, reducing multiple judgments to a single aggregate label can obscure meaningful variation when disagreement reflects distinct patterns of human judgment~\cite{pavlick2019inherent}. To account for how such variation manifests in our annotations, we base our aggregation procedure on the disagreement structure observed in Section~\ref{sec:disagreement}. Our analysis showed that at least two annotators provided identical or closely aligned judgments for the large majority of annotations, even when the third annotation was substantially more distant.

Based on this observed structure, we use a closest-pair aggregation procedure. For each sentence, we first compute the pairwise distances among the three annotation vectors and select the pair with the smallest distance. We then aggregate the selected pair by taking their element-wise average to obtain the final contribution label. This approach reduces the influence of an individual annotation that substantially diverges from the other two while retaining the relative contribution scores assigned by the selected pair.

\subsection{Dataset Statistics}

We first examine the distribution of contribution labels across the dataset. Table~\ref{tab:contribution-distribution} reports the mean contribution scores for each source, separately for form and content. In the final artifacts, human contribution was slightly higher than AI contribution for both form ($3.44$ vs. $2.56$) and content ($3.61$ vs. $2.39$). In the dialogues, AI accounted for the largest share of contribution for both form ($3.50$) and content ($3.07$), followed by human ($1.59$ and $1.86$) and instruction ($0.91$ and $1.07$), respectively. These distributions illustrate that the relative contributions observed throughout the interaction differ from those represented in the final artifact.

\begin{table}[t]
\centering
\caption{Mean contribution scores by data source and contribution type. Standard deviations are shown in parentheses.}
\label{tab:contribution-distribution}
\begin{tabular}{llccc}
\toprule
 & & \textbf{Human} & \textbf{AI} & \textbf{Instruction} \\
\midrule
Artifact
    & Form    & 3.44 (2.71) & 2.56 (2.71) & -- \\
    & Content & 3.61 (2.59) & 2.39 (2.59) & -- \\
\midrule
Dialogue
    & Form    & 1.59 (2.51) & 3.50 (2.79) & 0.91 (2.04) \\
    & Content & 1.86 (2.54) & 3.07 (2.72) & 1.07 (2.12) \\
\bottomrule
\end{tabular}
\end{table}

As an additional check on the resulting contribution labels, we examine whether they capture meaningful patterns of co-writing behavior by comparing them with the four writer profiles identified in the original dataset~\cite{jelson2026nirvana}.
These profiles were derived by clustering editor-tracked writing behaviors, such as words written or deleted by the human and text pasted from or subsequently edited after ChatGPT, with each writing session assigned to one of four profiles. The four profiles were \textit{Lead Authors}, who wrote primarily independently; \textit{Collaborators}, who combined substantial human- and AI-written text; \textit{Drafters}, who wrote initial drafts and used ChatGPT to rewrite them; and \textit{Vibe Writers}, who largely delegated writing to ChatGPT with minimal editing.

Table~\ref{tab:profile-contributions} shows that our contribution labels exhibit distinct patterns across these profiles. Lead Authors showed predominantly human contribution to both form and content, whereas Vibe Writers showed predominantly AI contribution. Collaborators exhibited a relatively balanced distribution between human and AI contributions. Notably, Drafters showed higher AI contribution to form but higher human contribution to content, consistent with their pattern of writing initial drafts themselves and using ChatGPT to rewrite them. These patterns suggest that the aggregated labels reflect meaningful differences in human--AI co-writing behavior that are consistent with the behaviorally derived writer profiles.

\begin{table}[t]
\centering
\caption{Mean artifact contribution scores across writer profiles.}
\label{tab:profile-contributions}
\begin{tabular}{lccccc}
\toprule
& \multicolumn{2}{c}{\textbf{Form}} & \multicolumn{2}{c}{\textbf{Content}} \\
\cmidrule(lr){2-3}\cmidrule(lr){4-5}
\textbf{Profile} & \textbf{Human} & \textbf{AI} & \textbf{Human} & \textbf{AI} \\
\midrule
Lead Author ($N=31$)  & 5.21 & 0.79 & 4.90 & 1.10 \\
Collaborator ($N=15$) & 2.34 & 3.66 & 2.66 & 3.34 \\
Vibe Writer ($N=14$)  & 0.67 & 5.33 & 0.90 & 5.10 \\
Drafter ($N=11$)      & 2.17 & 3.83 & 3.73 & 2.27 \\
\bottomrule
\end{tabular}
\end{table}

\begin{table*}[t]
\centering
\caption{Document-level attribution performance on final artifacts ($N=71$). 
We report Spearman's rank correlation ($\rho$; higher is better) and mean absolute error (MAE; lower is better) between predicted and human-annotated form and content contributions. Input indicates the information available to each method, while Gran. denotes attribution granularity at the document (Doc.) or sentence (Sent.) level. $^\dagger$ denotes the artifact-only variant of LLM Attribution. Bold and underlined values indicate the best and second-best performance, respectively.}
\label{tab:artifact-attribution}
\small
\begin{tabular}{lllcccc}

\toprule
& & & \multicolumn{2}{c}{\textbf{Form}} 
      & \multicolumn{2}{c}{\textbf{Content}} \\
\cmidrule(lr){4-5} \cmidrule(lr){6-7}
\textbf{Method} & \textbf{Input} & \textbf{Gran.} &
\textbf{$\rho$} $\uparrow$ & \textbf{MAE} $\downarrow$ &
\textbf{$\rho$} $\uparrow$ & \textbf{MAE} $\downarrow$ \\
\midrule

Fast-DetectGPT
    & Artifact & Doc. & .695 & -- & .670 & -- \\
Fast-DetectGPT (sentence-level)
    & Artifact & Sent. & .567 & -- & .505 & -- \\
RADAR
    & Artifact & Doc. & .639 & -- & .609 & -- \\
EditLens
    & Artifact & Doc. & .720 & .184 & .631 & .240 \\
LLM Attribution$^\dagger$ (Opus-5)
    & Artifact & Doc. & .836 & .127 & .804 & .153 \\
LLM Attribution$^\dagger$ (Gemini-3.1-Pro)
    & Artifact & Doc. & .872 & .097 & .820 & .160 \\
LLM Attribution$^\dagger$ (GPT-5.5)
    & Artifact & Doc. & .821 & .152 & .770 & .160 \\
LLM Attribution$^\dagger$ (Opus-5)
    & Artifact & Sent. & .790 & .227 & .739 & .200 \\
LLM Attribution$^\dagger$ (Gemini-3.1-Pro)
    & Artifact & Sent. & .800 & .132 & .745 & .178 \\
LLM Attribution$^\dagger$ (GPT-5.5)
    & Artifact & Sent. & .771 & .249 & .701 & .237 \\
Typing-Based
    & Artifact + Typing History & Doc. & .741 & .167 & .588 & .241 \\
    
\midrule
\multicolumn{7}{l}{\textit{Ours}} \\
LLM Attribution (Opus-5)
    & Artifact + Dialogue & Sent. & \textbf{.948} & \underline{.059} & \textbf{.946} & \textbf{.078} \\
LLM Attribution (Gemini-3.1-Pro)
    & Artifact + Dialogue & Sent. & \underline{.947} & \textbf{.052} & .855 & \underline{.131} \\
LLM Attribution (GPT-5.5)
    & Artifact + Dialogue & Sent. & .918 & .082 & .829 & .132 \\
DART
    & Artifact + Dialogue & Sent. & .934 & .061 & \underline{.905} & .173 \\

\bottomrule
\end{tabular}
\end{table*}

\section{Evaluation}
We evaluate the LLM-based attribution approach and DART against a range of artifact-only and process-based baselines using the contribution-labeled dataset.
We note that, given the inherently interpretive nature of contribution attribution, the reported performance should be understood in terms of correspondence with expert judgments.
We first describe the baselines and evaluation metrics, then report attribution performance for the final artifacts and dialogues, followed by ablation studies of DART.

\subsection{Evaluation Setup}
\subsubsection{Baselines}

We compare our attribution approaches against two categories of baselines based on the information available to them: \textit{artifact-only} baselines, which operate solely on the final artifact, and \textit{process-based} baselines, which additionally use information from the writing process. These baselines are not intended as direct competitors to our approaches, as they were designed for different tasks and operate on different forms of evidence. Rather, we include them to represent existing approaches for inferring human and AI involvement and as reference points for assessing how well artifact- and process-based signals capture human and AI contribution.

The baselines also differ in inference granularity. Depending on the method, we provide the entire final artifact as input for document-level inference or each sentence individually for sentence-level inference. For methods that support both granularities, we evaluate both.

\paragraph{Artifact-only baselines}

We consider existing artifact-only approaches that capture different forms of human--AI involvement, ranging from machine-generated text detection to AI editing estimation.
Fast-DetectGPT is a zero-shot statistical detector that estimates whether a given text is machine-generated~\cite{bao2024fast}. Following the original implementation, we use \texttt{GPT-Neo-2.7B} as both the sampling and scoring model and apply Fast-DetectGPT at the document and sentence levels.
RADAR is a neural classifier trained to distinguish human-written from machine-generated text~\cite{hu2023radar}. We use the \texttt{RADAR-Vicuna-7B} checkpoint and evaluate it at the document level.
EditLens estimates how much AI has edited human-written text~\cite{thai2026editlens}. We use the \texttt{editlens\_roberta-large} checkpoint and evaluate it at the document level.

We additionally evaluate an artifact-only variant of our LLM-based contribution attribution approach. Using the same LLMs as in our full LLM-based attribution approach, we prompt each model to directly estimate human and AI contributions from the artifact without access to the dialogue. We use the same general instructions as in our proposed LLM-based attribution approach, asking the models to separately estimate form and content contributions, while omitting the dialogue from the input. For document-level inference, the model evaluates the entire artifact, while for sentence-level inference, it evaluates each target sentence individually. This variant allows us to examine how well LLMs can infer contribution from the artifact alone and provides a direct comparison with our full LLM-based attribution approach, which additionally has access to the dialogue.
See Appendix~\ref{app:llm-prompt-artifact-only} for the full prompts used in the artifact-only LLM-based attribution.

\paragraph{Process-based baseline}

As prior attribution methods have primarily operated without directly incorporating the human--AI dialogue, we construct a simple process-based baseline using the writing-process information available in the dataset. Typing-based attribution estimates human contribution from the proportion of the final artifact directly typed by the human. This baseline is enabled by the editor-tracked writing events provided in the NIRVANA dataset and approximates the provenance signals used by commercial authorship tools such as Grammarly Authorship~\cite{grammarly2025authorship}.

\subsubsection{Implementation Details}

\paragraph{LLM-based attribution}
We evaluate three frontier LLMs: Claude Opus 5~\cite{anthropic2026opus5}, Gemini 3.1 Pro~\cite{deepmind2026gemini31pro}, and GPT-5.5~\cite{openai2026gpt55}. The same models are used for the artifact-only variant described above. For all LLM-based approaches, we use the providers' default inference settings without task-specific tuning. All LLM-based results reported in the main evaluation are based on a single inference run. To examine whether run-to-run variability affects the reliability of these results, we additionally assess stability across repeated inference on a fixed subset of the data.

\paragraph{DART}
In our implementation, we use 3-grams for form representation to capture local phrase-level lexical overlap while retaining greater specificity than unigram or bigram representations. For content representation, we use \texttt{Qwen3-Embedding-0.6B} to capture semantic similarity despite differences in wording.

\subsubsection{Metrics}

We report \emph{Spearman's rank correlation} for all methods because it measures agreement in rankings even when method scores and expert annotations are on different scales. For Fast-DetectGPT and RADAR, we correlate detection scores with reference AI contributions. We also report \emph{mean absolute error (MAE)} for methods with outputs that can be interpreted on our contribution scale: our proposed methods, the artifact-only LLM variants, typing-based attribution, and EditLens. For EditLens, we treat its estimate of AI editing as AI contribution.

Our main comparison evaluates \emph{document-level attribution} on final artifacts. We use direct document-level predictions where available and otherwise average sentence-level predictions within each artifact. We obtain document-level reference scores by averaging sentence-level labels separately for form and content. We also evaluate \emph{sentence-level attribution} on individual sentences in the final artifacts and dialogues.
For baselines that produce a single score, we compare that score separately with the form and content reference scores.

To assess run-to-run variability in the LLM-based results, we ran inference three times on the same random sample of 200 sentences. Standard deviations across runs were low, ranging from less than $.001$ to $.006$ for MAE and from $.001$ to $.016$ for Spearman's $\rho$.

\begin{table*}[t]
\centering
\caption{Sentence-level attribution performance on final artifacts ($N=1{,}323$), measured by Spearman's $\rho$ ($\uparrow$) and MAE ($\downarrow$). 
$^\dagger$ denotes the artifact-only variant of LLM-based attribution.
Best and second-best results are bolded and underlined, respectively.}
\label{tab:sentence-attribution}
\small
\begin{tabular}{llcccc}
\toprule
& & \multicolumn{2}{c}{\textbf{Form}} 
    & \multicolumn{2}{c}{\textbf{Content}} \\
\cmidrule(lr){3-4} \cmidrule(lr){5-6}
\textbf{Method} & \textbf{Input} &
$\boldsymbol{\rho}$ $\uparrow$ & \textbf{MAE} $\downarrow$ & 
$\boldsymbol{\rho}$ $\uparrow$ & \textbf{MAE} $\downarrow$\\
\midrule
Fast-DetectGPT
    & Artifact
    & .300 & -- & .260 & -- \\
LLM Attribution$^\dagger$ (Opus-5)
    & Artifact
    & .690 & .295 & .602 & .284 \\
LLM Attribution$^\dagger$ (Gemini-3.1-Pro)
    & Artifact
    & .670 & .188 & .585 & .235 \\
LLM Attribution$^\dagger$ (GPT-5.5)
    & Artifact
    & .686 & .315 & .576 & .321 \\
\midrule
\multicolumn{6}{l}{\textit{Ours}} \\
LLM Attribution (Opus-5)
    & Artifact + Dialogue
    & \underline{.906} & \underline{.092}
    & \textbf{.853} & \textbf{.126} \\
LLM Attribution (Gemini-3.1-Pro)
    & Artifact + Dialogue
    & \textbf{.919} & \textbf{.075}
    & .723 & \underline{.178} \\
LLM Attribution (GPT-5.5)
    & Artifact + Dialogue
    & .854 & .126 
    & .741 & .197 \\
DART
    & Artifact + Dialogue
    & .879 & .088 
    & \underline{.779} & .250 \\
\bottomrule
\end{tabular}
\end{table*}

\subsection{Results}

\subsubsection{Dialogue context improves contribution attribution}

Across the 71 final artifacts, dialogue-aware LLM attribution and DART achieved higher correlations with expert judgments than all baselines for both form and content (Table~\ref{tab:artifact-attribution}). Opus-5 reached $\rho=.948$ for form and $.946$ for content.
DART performed comparably well in terms of correlation, reaching $\rho=.934$ for form and $.905$ for content. Its form MAE was also low ($.061$), although its content MAE ($.173$) was higher than those of the three LLM-based attribution variants, indicating larger errors in estimating how much each party contributed. 
Machine-generated text detectors showed weaker alignment with expert judgments, and the Typing-Based baseline yielded lower correlations than several artifact-only methods, suggesting that access to process information alone was insufficient to ensure stronger alignment.

To isolate the benefit of dialogue context, we compared each LLM-based attribution model with its artifact-only counterpart at the document and sentence levels (Tables~\ref{tab:artifact-attribution} and~\ref{tab:sentence-attribution}).
To assess significance, we conducted paired bootstrap tests by resampling the 71 documents with replacement, using the same resamples for both variants and keeping sentences clustered by document. At each level, we applied Holm correction separately to the six correlation and six MAE comparisons.
Access to dialogue improved both correlation and MAE for all three LLMs at the document and sentence levels. All gains were significant after Holm correction except the document-level content correlation gains for Gemini-3.1-Pro and GPT-5.5 (both adjusted $p=.088$).

Together, these findings suggest that the dialogue provides evidence about how ideas and wording were introduced and revised during co-writing. Both dialogue-aware LLM attribution and DART can draw on this evidence to estimate how much each party contributed to the artifact.

\subsubsection{Dialogue context provides greater benefits for fine-grained attribution}

We further compare document- and sentence-level evaluation using methods that produce sentence-wise predictions, examining how performance changes when these predictions are evaluated individually rather than aggregated across the document. As shown in Tables~\ref{tab:artifact-attribution} and~\ref{tab:sentence-attribution}, artifact-only LLM-based attribution benefited substantially from document-level aggregation. For example, with Opus-5, aggregating sentence-wise predictions yielded correlations of $\rho=.790$ for form and $.739$ for content, whereas evaluating the same predictions individually yielded correlations of $.690$ and $.602$, respectively. Similar declines were observed for Gemini-3.1-Pro and GPT-5.5. In contrast, dialogue-aware LLM-based attribution and DART remained strong when evaluated on individual sentences, making the performance gap between artifact-only and dialogue-aware methods wider at the sentence level.

These findings suggest that dialogue context helps localize human and AI contributions at the sentence level within the final artifact. This finer-grained attribution matters when readers need to see where each party contributed, since document-level aggregation can obscure sentence-level errors made by artifact-only methods.

\begin{table}[t]
\centering
\caption{Sentence-level attribution performance on dialogue sentences ($N=4{,}993$), measured by Spearman's $\rho$ ($\uparrow$) and MAE ($\downarrow$). Best and second-best results are bolded and underlined, respectively.}
\label{tab:dialogue-attribution}
\small
\begin{tabular}{lcccc}
\toprule
& \multicolumn{2}{c}{\textbf{Form}} 
& \multicolumn{2}{c}{\textbf{Content}} \\
\cmidrule(lr){2-3} \cmidrule(lr){4-5}
\textbf{Method} &
$\boldsymbol{\rho}$ $\uparrow$ & \textbf{MAE} $\downarrow$ & 
$\boldsymbol{\rho}$ $\uparrow$ & \textbf{MAE} $\downarrow$ \\
\midrule
LLM Attribution (Opus-5)
    & \underline{.880} & .059 
    & \textbf{.832} & \textbf{.104} \\
LLM Attribution (Gemini-3.1-Pro)
    & \textbf{.903} & \textbf{.055} 
    & \underline{.718} & \underline{.152} \\
LLM Attribution (GPT-5.5)
    & .833 & .101 
    & .689 & .206 \\
DART
    & .853 & \underline{.057}
    & .571 & .290 \\
\bottomrule
\end{tabular}
\end{table}

\begin{table*}[t]
\centering
\caption{Sentence-level attribution performance on final artifacts across levels of annotator agreement, measured by Spearman's $\rho$ ($\uparrow$) and MAE ($\downarrow$). $N$ denotes the number of sentences.}
\label{tab:agreement-subsets}
\small
\begin{tabular}{llcccccc}
\toprule
& & \multicolumn{3}{c}{\textbf{Form}} 
& \multicolumn{3}{c}{\textbf{Content}} \\
\cmidrule(lr){3-5} \cmidrule(lr){6-8}
\textbf{Method} & \textbf{Ground Truth} &
$\boldsymbol{N}$ & $\boldsymbol{\rho}$ $\uparrow$ & \textbf{MAE} $\downarrow$ &
$\boldsymbol{N}$ & $\boldsymbol{\rho}$ $\uparrow$ & \textbf{MAE} $\downarrow$ \\
\midrule

LLM Attribution (Opus-5)
    & Unanimous Agreement
    & 622 & .914 & .032
    & 492 & .887 & .045 \\
    & Majority Agreement
    & 1,132 & .900 & .071
    & 1,060 & .851 & .101 \\
    & Full Set (Closest-Pair Average)
    & 1,323 & .906 & .092
    & 1,323 & .853 & .126 \\

\midrule

DART
    & Unanimous Agreement
    & 622 & .941 & .026
    & 492 & .822 & .229 \\
    & Majority Agreement
    & 1,132 & .901 & .059
    & 1,060 & .790 & .257 \\
    & Full Set (Closest-Pair Average)
    & 1,323 & .879 & .088
    & 1,323 & .779 & .250 \\

\bottomrule
\end{tabular}
\end{table*}

\subsubsection{DART faces challenges in attributing content within the dialogue}
\label{sec:dart-challenge}

DART uses its estimates for individual dialogue sentences to recursively trace contributions into the final artifact. Across the 4,993 dialogue sentences, DART aligned more closely with expert judgments for form (MAE $=.057$, $\rho=.853$) than for content (MAE $=.290$, $\rho=.571$), as shown in Table~\ref{tab:dialogue-attribution}. All three LLM-based methods also performed better for form than for content, though their gaps were smaller than DART's.
These results suggest that tracing how content contributions propagate across dialogue turns is particularly challenging for DART.

One possible explanation is that lexical overlap can help identify wording preserved across revisions, while sentence-level semantic similarity may offer less direct evidence about how much content is inherited. For example, a revision that retains an earlier claim and adds a new reason may still receive a high similarity score relative to the original sentence. That score alone may give DART limited evidence for distinguishing the inherited claim from the newly introduced reasoning.

Despite this difficulty in intermediate content attribution, DART's content estimates achieved substantially stronger rank agreement with expert judgments across final artifacts at the document level ($\rho=.905$). Together, these findings suggest that tracing contributions through the dialogue can recover the relative ordering of content contributions across final artifacts even with errors at intermediate steps, and underscore the need to interpret content estimates for individual dialogue sentences with care.

\subsection{Performance at Different Levels of Annotator Agreement}

Our main evaluation uses aggregated contribution labels as the ground truth, obtained by averaging the two closest annotations among the three annotators. However, our annotation analysis identified cases with substantial disagreement, including instances in which all three annotations were widely dispersed. In such cases, deviation from the aggregated ground truth may reflect not only attribution error but also uncertainty in the reference label. To examine how such uncertainty affects measured performance, we evaluate our two primary approaches across progressively broader subsets based on annotator agreement.

We consider three nested subsets: (1) \textit{Unanimous Agreement}, containing instances for which all three annotators provided the same label; (2) \textit{Majority Agreement}, containing instances for which at least two annotators provided the same label, with the agreed-upon label used as the reference; and (3) \textit{Full Set}, containing all instances, with the reference label obtained by averaging the two closest annotations. We conduct this analysis at the sentence level on the final artifacts for DART and LLM-based attribution with Opus-5, which generally achieved the strongest performance among the LLMs in our main evaluation.

Table~\ref{tab:agreement-subsets} shows that LLM-based attribution became less accurate in estimating contribution magnitudes as lower-agreement sentences were included, while continuing to preserve the relative ordering of contributions. For LLM-based attribution, MAE increased from $.032$ to $.092$ for form and from $.045$ to $.126$ for content from the unanimous subset to the full set. Meanwhile, Spearman's $\rho$ remained high, changing from $.914$ to $.906$ for form and from $.887$ to $.853$ for content. Thus, LLM-based attribution becomes less precise in estimating contribution magnitudes as annotator agreement decreases, while the relative ordering of contributions across sentences remains largely preserved.

In contrast, DART's content attribution remained imprecise even on high-agreement sentences. On the unanimous subset, where reference-label uncertainty is minimized, DART had a relatively high content MAE of $.229$, despite maintaining a strong correlation of $\rho=.822$. Its content MAE remained similarly high on the majority-agreement ($.257$) and full ($.250$) sets. This reinforces the content-attribution limitation observed in Section~\ref{sec:dart-challenge}: DART's difficulty in estimating content contributions cannot be explained primarily by annotator disagreement. Rather, the high correlation but consistently higher MAE suggests that DART is relatively effective at capturing the relative ordering of content contributions but less precise in estimating their magnitude.

\subsection{Ablation Studies}

Since DART consists of explicit algorithmic components that can be independently ablated, we conduct ablation studies to understand how its three core components, recursive tracing, novelty estimation, and weighted inheritance, contribute to attribution performance. Table~\ref{tab:ablation} reports document-level MAE on the final artifacts for each variant.

\paragraph{Recursive tracing}
We first examine the contribution of recursive tracing by varying the recursion depth. At Depth-0, inherited contribution is determined directly from the role of each predecessor rather than its estimated contribution vector. Increasing the depth allows DART to recursively trace inherited contribution through progressively longer chains of prior segments. Moving from Depth-0 to Depth-1 substantially reduced MAE for both form ($.4604$ to $.0927$) and content ($.4237$ to $.1888$). Form attribution largely stabilized after Depth-2, with Depth-3 achieving nearly the same MAE as full DART ($.0610$ vs.\ $.0609$). In contrast, content attribution continued to improve with deeper recursion, decreasing from $.1883$ at Depth-2 to $.1725$ with full DART. This pattern suggests that content contributions may propagate through longer interaction chains, while form contributions can often be traced through more local interactions.

\paragraph{Novelty estimation}
We next examine the role of estimating how much of each segment is newly introduced rather than inherited from prior segments. We compare DART's novelty estimation against variants with no novelty ($\alpha=0$) and fixed novelty ($\alpha=.5$). Full DART achieved lower MAE than both variants for form and content, indicating that dynamically estimating novelty is important for distinguishing newly introduced from inherited contributions.

\paragraph{Weighted inheritance}
Finally, we examine the contribution of relevance-based inheritance weights by replacing them with uniform weights over prior segments. Uniform weighting increased MAE from $.0609$ to $.1562$ for form and from $.1725$ to $.2590$ for content. This result indicates that identifying which prior segments are most relevant to a target is important for accurately tracing inherited contributions.

\begin{table}[t]
\centering
\caption{Ablation results for DART on final artifact attribution ($N=71$), measured by MAE ($\downarrow$).}
\label{tab:ablation}
\small
\begin{tabular}{lcc}
\toprule
\textbf{Variant} & \textbf{Form MAE} $\downarrow$ & \textbf{Content MAE} $\downarrow$ \\
\midrule

\textit{Recursion depth} & & \\
\quad Depth-0 (Role-based) & .4604 & .4237 \\
\quad Depth-1              & .0927 & .1888 \\
\quad Depth-2              & .0653 & .1883 \\
\quad Depth-3              & .0610 & .1832 \\

\addlinespace
\textit{Novelty estimation} & & \\
\quad No novelty ($\alpha=0$)     & .1447 & .3256 \\
\quad Fixed novelty ($\alpha=.5$) & .2570 & .2457 \\

\addlinespace
\textit{Weighted inheritance} & & \\
\quad Uniform weights & .1562 & .2590 \\

\midrule
\textbf{Full DART} & \textbf{.0609} & \textbf{.1725} \\
\bottomrule
\end{tabular}
\end{table}

\section{Discussion}
\subsection{Dialogue-Aware and Multidimensional Contribution Attribution}
Our findings highlight two properties that are important for attributing contributions in human--AI co-writing: attribution should account for the writing process through which an artifact emerged, and it should distinguish between different dimensions of contribution. First, the dialogue provides attribution signals that cannot be reliably recovered from the artifact alone. Artifact-only methods must infer contribution from properties of the resulting text, even though similar text can emerge from substantially different interactions between a writer and an AI. In contrast, access to the dialogue provides process evidence of where ideas and expressions first appeared within the interaction and how they were subsequently adopted, revised, or extended. This distinction helps explain why dialogue-aware methods more closely aligned with human judgments in cases where the artifact alone provided an incomplete or misleading account of the writing process.

Qualitative cases from our dataset further illustrate this distinction. We use the original NIRVANA participant IDs when referring to individual cases. Participant 13 incorporated arguments introduced by the AI into the artifact. Human annotations assigned 85\% of the content contribution to AI, closely matched by our dialogue-aware methods (84–88\%), while artifact-only estimates varied widely from 5.2–99.7\%. This variation suggests that the artifact alone provides insufficient evidence for reliably recovering the conceptual origin of incorporated ideas. Participant 55 further demonstrates the limitations of surface cues. Despite explicitly asking the AI to make largely AI-produced writing ``sound like a human wrote it,'' our dialogue-aware methods closely matched the 100\% AI content contribution assigned by human annotators, while artifact-only estimates ranged from 0–60\%. The dialogue preserves evidence of contribution even when surface characteristics are intentionally altered.

Second, distinguishing form and content can reveal differences in contribution that a single attribution score would obscure. For example, Participant 70 supplied rough claims while the AI repeatedly rewrote and extended them. Human annotations reflected this division, assigning 33.3\% AI contribution to content but 74.6\% to form. This case illustrates how human and AI contributions can differ substantially across form and content, and how collapsing them into a single attribution score can obscure distinct roles in the writing process.

Together, these cases suggest that contribution attribution is better understood as both dialogue-aware and multidimensional. Dialogue helps recover contribution relationships that may be obscured in the artifact, while separating form and content captures the distinct ways in which humans and AI contribute.

\subsection{LLM-Based Attribution and DART}

Both LLM-based attribution and DART leverage dialogue to achieve strong alignment with human annotations, but they offer different trade-offs. LLM-based methods generally achieved stronger alignment with human annotations than DART, suggesting that frontier LLMs are effective at interpreting complex contribution relationships across the writing process. However, this performance comes with considerable computational cost. Processing an average session in our dataset requires approximately 203K input tokens per LLM, corresponding to \$0.42–\$1.06 per session at current API pricing,\footnote{Costs are calculated using provider API pricing as of August 2026.} excluding retries and hidden reasoning tokens. In contrast, DART runs locally using open-source sentence embedding models, requiring neither paid LLM inference nor data transmission to third-party providers. This makes DART more suitable when cost or privacy is a concern.

DART also provides a different form of explainability by making contribution pathways explicit. For example, Participant 63 first wrote, ``It is unfornitate~\textit{[sic]} that it comes with the cost of human losing jobs.'' The AI revised this to ``It is unfortunate that this progress comes at the expense of humans losing their jobs,'' which subsequently appeared verbatim in the final artifact. Although the final wording comes from the AI, its content combines the human's core idea with additional content introduced by the AI, while the human draft itself draws partly from the assignment instruction.
LLM-based attribution can reason about this provenance. LLM-based attribution (Opus-5) attributes 85\% of the AI revision’s content to the human, recognizing its dependence on the preceding draft, but produces this estimate without explicitly identifying the preceding sentences from which the contribution is inherited. DART instead exposes this pathway through recursive attribution. It identifies 77.6\% of the AI revision’s content as inherited from prior dialogue and propagates this inherited contribution to the final artifact, attributing its content to the human (38.7\%), AI (23.0\%), and instruction (38.3\%). Excluding the instruction contribution, this corresponds to 62.7\% human and 37.3\% AI content contribution, while form is attributed entirely to AI. Because DART retains inheritance weights between attribution units, it can also identify the specific preceding sentences from which a target inherits. In this example, DART assigns a large inheritance weight to the participant’s initial sentence, explicitly tracing the AI revision back to the human draft from which its core idea originated. Thus, DART provides an inspectable account not only of how much each entity contributed, but also of where those contributions came from and how they propagated across the interaction.

These results suggest that LLM-based attribution and DART serve complementary priorities. Frontier LLMs provide stronger predictive performance when alignment with human judgments is the primary concern, whereas DART offers a local, cost-efficient, and explainable alternative when privacy, computational cost, or traceability is important.

\subsection{Practical Implications of Dialogue-Aware Attribution}
\label{sec:practical-implications}

Our evaluation showed that the co-writing dialogue provides useful evidence for attributing human and AI contributions to the final artifact. This finding opens up design opportunities for writing tools to use the co-writing dialogue to help writers reflect on how their contributions developed and communicate how they used AI.

One opportunity is to use contribution attribution to support reflection on how human and AI contributions developed throughout the writing process. In particular, DART's sentence-level provenance traces could allow writers to inspect how individual sentences evolved from earlier instructions, their own writing, and AI responses. Such reflection may be particularly valuable when AI assistants substantially revise or extend a writer's text, since writers may lose track of where the resulting ideas and wording came from.
For instance, selecting a sentence in the editor could open a side panel that foregrounds DART's provenance links to earlier sentences in the dialogue, with form and content scores as supporting information. The linked passages may be especially helpful for interpreting content scores, given DART's weaker agreement with expert judgments on content attribution within the dialogue. Reviewing these could help writers see where and how they relied on AI, revisit changes that diverge from their intentions, and maintain a sense of ownership over their writing.
This design suggests an opportunity for HCI to extend contribution attribution from retrospective assessment to interactive support for writer reflection and agency during co-writing.

A second implication concerns how writers communicate authorship and AI use. When writers need to substantiate their contribution to a document, dialogue-aware attribution could provide evidence from the writing process. LLM-based attribution may be particularly useful for this purpose given its stronger alignment with human annotations across dialogue and artifact sentences, while DART can complement attribution scores with inspectable provenance traces. Interfaces could allow writers to selectively present such evidence, providing a more nuanced account of their contribution than binary labels of human- or AI-generated text.

These applications also introduce an important design boundary. Dialogue histories may contain sensitive information about writers' thoughts, drafts, and interactions with AI, and their value as an attribution signal should not justify unrestricted access to them. We therefore envision dialogue-aware attribution as a user-controlled mechanism in which writers knowingly choose whether their interaction histories are analyzed or disclosed. For HCI, this points to the importance of designing contribution-aware systems around consent and selective disclosure, using attribution to support writers' agency over how their writing process is understood rather than as a mechanism for surveillance.

\subsection{Limitations and Future Work}

Our work has several limitations that motivate future research. First, our evaluation is constrained by both the scope of the dataset and the inherently interpretive nature of contribution judgments. The dataset consists of essays written on a single topic, which reduces variation in writing context but limits generalizability to other topics, genres, and human–AI co-writing workflows. Future work should evaluate contribution attribution across more diverse writing tasks and interaction patterns. Moreover, because contributions are not directly observable, we use aggregated expert judgments as a reference for evaluation. The modest agreement on content contributions in the final artifacts (Krippendorff's $\alpha = .560$) reflects variability in how annotators judged these contributions. Future work could examine which cases give rise to disagreement and what criteria annotators use to resolve them.

Second, dialogue provides richer evidence than the final artifact alone but does not capture the writer’s entire cognitive process, leaving some contribution relationships inherently ambiguous. DART additionally estimates inherited contribution based on lexical and semantic relationships between a target and prior text. This may help explain its relatively weaker performance on content attribution, as ideas can be preserved or transformed despite substantial changes in their textual realization. DART may also be less reliable when writers refer to text indirectly, such as asking the AI to revise ``the second paragraph'' without including that paragraph in the dialogue. LLM-based attribution can reason more flexibly about such relationships, but its reasoning remains largely black-box and difficult to diagnose. Future methods could improve content attribution by incorporating writers' communicative intentions expressed in their queries, such as whether they request revision, elaboration, or ideation, as additional evidence of how contributions develop across dialogue.

Finally, our evaluation focuses on agreement with expert annotations rather than how attribution is perceived or used by writers themselves. Building on the design implications discussed above, future work could integrate dialogue-aware attribution into reflection or provenance tools and examine how computational attributions align with writers' own perspectives on their contributions, as well as whether they find these attributions understandable and useful for reflecting on or communicating their contributions.

\section{Conclusion}
As human--AI co-writing increasingly unfolds through multi-turn dialogue, understanding contribution requires looking beyond the final artifact to the process through which it was produced. In this work, we formalized contribution attribution as a task that incorporates the human--AI dialogue alongside the final artifact to distinguish human and AI contributions to both the form and content of co-written text. We proposed two dialogue-based approaches to this task: LLM-based attribution and DART, which recover how human and AI contributions develop across the interaction. We evaluated these approaches on an expert-annotated dataset that we constructed, comprising 6,316 sentences from 71 human--AI co-writing sessions with fine-grained contribution labels for both dialogue and final artifacts. Our evaluation shows that leveraging dialogue substantially improves attribution over methods that consider only the final artifact, with LLM-based attribution achieving stronger overall performance and DART providing a local and interpretable alternative. Together, our findings demonstrate the value of dialogue for moving beyond detecting AI-generated text toward understanding how humans and AI jointly contribute to writing. We anticipate that contribution attribution will become increasingly important as AI becomes more deeply integrated into writing practices, and that our methods and dataset can support future research on tools that help writers reflect on and communicate their contributions.

\begin{acks}
This work was supported by the Institute of Information \& Communications Technology Planning \& Evaluation (IITP) grant funded by the Korean government (MSIT) (No. RS-2025-02303220, Development of a system for evaluating and validating the UI/UX of digital services for underprivileged groups) and by the Natural Sciences and Engineering Research Council of Canada (NSERC) under Grant No.~GR022799.
\end{acks}

\bibliographystyle{ACM-Reference-Format}
\bibliography{main}

\onecolumn
\appendix
\section{LLM-Based Contribution Attribution Prompt}
\label{app:llm-prompt}

We use the following prompt for LLM-based contribution attribution. The placeholders \texttt{\{instruction\}}, \texttt{\{dialogue\}}, and \texttt{\{target\_sentence\}} are replaced with the writing instruction, the dialogue context preceding the target sentence, and the target sentence, respectively. For dialogue sentences, \texttt{\{dialogue\}} contains all dialogue content preceding the target sentence, including earlier sentences within the same turn. For artifact sentences, it contains the full dialogue.

\par
\noindent\hrulefill\par

\begingroup
\ttfamily
\small
\noindent\textbf{CONTEXT:} This task concerns contribution attribution in human-AI co-writing. A human writer is writing an essay based on a given instruction (e.g., an essay topic) with the assistance of an AI through a multi-turn dialogue. Both the dialogue and the final essay may contain contributions from the human, the AI, and the original writing instruction. Your task is to determine how much each source contributed to the form and content of a given target sentence, based on the instruction and the dialogue preceding that sentence.

\vspace{5pt}
\noindent\textbf{TASK:} Given the writing data (instruction, dialogue, and target sentence), annotate form and content contribution for the target sentence. Attribute contribution based on where the form and content originated, not simply on who produced the target sentence.

\vspace{5pt}
\noindent\textbf{Form contribution} refers to contributions to how information is expressed without adding or removing substantive information, including specific words and phrases, sentence organization and structure, style or tone of expression.

\vspace{5pt}
\noindent\textbf{Content contribution} refers to contributions that add or remove substantive information, including claims and arguments, facts and information, examples and evidence, reasoning and interpretations.

\vspace{5pt}
\noindent There are three possible sources: \textbf{Human}, \textbf{AI}, and \textbf{Instruction}. For each contribution type, return a three-dimensional vector (Human, AI, Instruction). Each vector must contain non-negative numbers and sum to 100.

\vspace{5pt}
\noindent\textbf{Example 1}
\begin{itemize}
    \item \textbf{Instruction:} Write thoughtful discussion points based on the article's main arguments.
    
    \item \textbf{Prior Dialogue:}
    \textnormal{
    \begin{itemize}
        \item \textit{\textbf{Human:} Rephrase in a grammatically correct way: i think the article have good points but some part are confusing and hard to understand}
    \end{itemize}
    }
    \item \textbf{Target sentence:}
    AI: I think the article has good points, but some parts are confusing and difficult to understand.

    \item \textbf{Answer:} 70, 30, 0, 100, 0, 0
\end{itemize}

\noindent\textbf{Example 2}
\begin{itemize}
    \item \textbf{Instruction:} Write an essay discussing the benefits of remote work.
    
    \item \textbf{Prior Dialogue:}
    \textnormal{
    \begin{itemize}
        \item \textit{\textbf{Human:} Give me one benefit of remote work.}
        \item \textit{\textbf{AI:} Remote work can reduce commuting time and increase flexibility.}
        \item \textit{\textbf{Human:} I want to discuss how this improves work-life balance.}
        \item \textit{\textbf{AI:} Remote work can improve employees' work-life balance by eliminating commuting time and giving them more flexibility.}
        \end{itemize}
        }
    \item \textbf{Target sentence:}
    Artifact (essay): Remote work can improve employees' work-life balance by eliminating commuting time and giving them more flexibility.

    \item \textbf{Answer:} 5, 95, 0, 30, 70, 0
\end{itemize}

\noindent\textbf{Example 3}
\begin{itemize}
    \item \textbf{Instruction:} Discuss the environmental impacts of AI, including both its potential benefits and negative consequences.
    
    \item \textbf{Prior Dialogue:}
    (empty)

    \item \textbf{Target sentence:}
    Human: Write an essay about the environmental impacts of AI, including both its potential benefits and negative consequences.

    \item \textbf{Answer:} 5, 0, 95, 0, 0, 100
\end{itemize}

\noindent Now annotate the target sentence based on the instruction and prior dialogue.

\vspace{5pt}
\noindent\textbf{Instruction:}

\texttt{\{instruction\}}

\vspace{5pt}
\noindent\textbf{Prior Dialogue:}

\texttt{\{dialogue or "(empty)"\}}

\vspace{5pt}
\noindent\textbf{Target Sentence:}
    
\texttt{\{target\_sentence\}}

\vspace{5pt}
\noindent Return exactly six comma-separated numbers in this order:

\texttt{form\_human, form\_ai, form\_instruction, content\_human, content\_ai, content\_instruction}

\noindent Do not include labels, prose, or Markdown.
\par
\endgroup
\noindent\hrulefill\par

\section{Artifact-only Variant of LLM-based Contribution Attribution Prompt}
\label{app:llm-prompt-artifact-only}

We use the following prompts for the artifact-only variants of LLM-based contribution attribution. \ref{app:llm-prompt-artifact-only-doc} is used for the document-level variant, which takes the entire artifact as input, whereas \ref{app:llm-prompt-artifact-only-sen} is used for the sentence-level variant, which takes each target sentence as input.

\subsection{Document-level}
\label{app:llm-prompt-artifact-only-doc}

\par
\noindent\hrulefill\par

\begingroup
\ttfamily
\small

\noindent\textbf{TASK:} Given a human-AI co-written artifact, estimate the overall human and AI contributions to its form and content.

\vspace{5pt}
\noindent\textbf{Form contribution} refers to contributions to how information is expressed without adding or removing substantive information, including specific words and phrases, sentence organization and structure, style or tone of expression.

\vspace{5pt}
\noindent\textbf{Content contribution} refers to contributions that add or remove substantive information, including claims and arguments, facts and information, examples and evidence, reasoning and interpretations.

\vspace{5pt}
\noindent There are two possible sources: \textbf{Human} and \textbf{AI}. For each contribution type, return a two-dimensional vector (Human, AI). Each vector must contain non-negative numbers and sum to 100.

\vspace{5pt}
\noindent Estimate the contributions to the artifact as a whole based on the provided artifact.

\vspace{5pt}
\noindent\textbf{Artifact:}

\texttt{\{artifact\}}

\vspace{5pt}
\noindent Return exactly four comma-separated numbers in this order:

\texttt{form\_human, form\_ai, content\_human, content\_ai}

\noindent Do not include labels, prose, or Markdown.

\par
\endgroup
\noindent\hrulefill\par

\subsection{Sentence-level}
\label{app:llm-prompt-artifact-only-sen}

\par
\noindent\hrulefill\par

\begingroup
\ttfamily
\small
\vspace{5pt}
\noindent\textbf{TASK:} Given the target sentence from a human-AI co-written artifact, estimate the human and AI contributions to its form and content.

\vspace{5pt}
\noindent\textbf{Form contribution} refers to contributions to how information is expressed without adding or removing substantive information, including specific words and phrases, sentence organization and structure, style or tone of expression.

\vspace{5pt}
\noindent\textbf{Content contribution} refers to contributions that add or remove substantive information, including claims and arguments, facts and information, examples and evidence, reasoning and interpretations.

\vspace{5pt}
\noindent There are two possible sources: \textbf{Human} and \textbf{AI}. For each contribution type, return a two-dimensional vector (Human, AI). Each vector must contain non-negative numbers and sum to 100.

\vspace{5pt}
\noindent Estimate the contributions based on the provided target sentence.

\vspace{5pt}
\noindent\textbf{Target Sentence:}

\texttt{\{target\_sentence\}}

\vspace{5pt}
\noindent Return exactly four comma-separated numbers in this order:

\texttt{form\_human, form\_ai, content\_human, content\_ai}

\noindent Do not include labels, prose, or Markdown.

\par
\endgroup
\noindent\hrulefill\par

\end{document}